\documentclass[authoryear,preprint,review,12pt]{elsarticle} 

\journal{Social Networks}

\usepackage{graphicx}
\usepackage[english]{babel} 
\usepackage[utf8]{inputenc} 
\usepackage[T1]{fontenc} 
\usepackage{lmodern}
\usepackage[final]{pdfpages}

\usepackage{amsmath, amsthm, amssymb, amsfonts,mathrsfs} 
\usepackage[margin=1.15in]{geometry}

\theoremstyle{plain}

\theoremstyle{definition}
\newtheorem{definition}{Definition}
\newtheorem{example}{Example}

\theoremstyle{remark}
\newtheorem{remark}{Remark}

\usepackage {tikz} 
\usepackage{color}
\usepackage{listings}

\definecolor{codegreen}{rgb}{0,0.6,0}
\definecolor{codegray}{rgb}{0.5,0.5,0.5}
\definecolor{codepurple}{rgb}{0.58,0,0.82}
\definecolor{backcolour}{rgb}{0.95,0.95,0.92}

\lstdefinestyle{mystyle}{
    backgroundcolor=\color{backcolour},   
    commentstyle=\color{codegreen},
    keywordstyle=\color{magenta},
    numberstyle=\tiny\color{codegray},
    stringstyle=\color{codepurple},
    basicstyle=\ttfamily\footnotesize,
    breakatwhitespace=false,         
    breaklines=true,                 
    captionpos=b,                    
    keepspaces=true,                 
    numbers=left,                    
    numbersep=5pt,                  
    showspaces=false,                
    showstringspaces=false,
    showtabs=false,                  
    tabsize=2
}

\definecolor{bleudefrance}{rgb}{0.19, 0.55, 0.91}
\usepackage[hidelinks,
            colorlinks = true,
            linkcolor = black,
            urlcolor  = black,
            citecolor = bleudefrance,
            anchorcolor = bleudefrance]{hyperref}

\usepackage{appendix}
\usepackage{multicol}
\usepackage{caption}
\usepackage{subcaption}
\usepackage{eurosym}
\usepackage[acronym,shortcuts]{glossaries}
\usepackage[authoryear]{natbib}
\usepackage{url}

\usepackage{setspace}

\usepackage{tikz}
\usepackage{booktabs}

\usepackage{adjustbox} 
\usepackage{array} 
\usepackage{makecell}

\usepackage{thmtools}

\begin{document}

\renewcommand{\AA}{\mathbb{A}}
\newcommand{\BB}{\mathbb{B}}
\newcommand{\CC}{\mathbb{C}}
\newcommand{\DD}{\mathbb{D}}
\newcommand{\EE}{\mathbb{E}}
\newcommand{\FF}{\mathbb{F}}
\newcommand{\GG}{\mathbb{G}}
\newcommand{\HH}{\mathbb{H}}
\newcommand{\KK}{\mathbb{K}}
\newcommand{\NN}{\mathbb{N}}
\newcommand{\OO}{\mathbb{O}}
\newcommand{\PP}{\mathbb{P}}
\newcommand{\RR}{\mathbb{R}}
\newcommand{\TT}{\mathbb{T}}
\newcommand{\ZZ}{\mathbb{Z}}

\newcommand{\cA}{\mathcal{A}}
\newcommand{\cC}{\mathcal{C}}
\newcommand{\cD}{\mathcal{D}}
\newcommand{\cE}{\mathcal{E}}
\newcommand{\cF}{\mathcal{F}}
\newcommand{\cG}{\mathcal{G}} 
\newcommand{\cI}{\mathcal{I}} 
\newcommand{\cK}{\mathcal{K}}
\newcommand{\cO}{\mathcal{O}} 
\newcommand{\cM}{\mathcal{M}} 
\newcommand{\cN}{\mathcal{N}} 
\newcommand{\cL}{\mathcal{L}} 
\newcommand{\cP}{\mathcal{P}} 
\newcommand{\cQ}{\mathcal{Q}} 
\newcommand{\cS}{\mathcal{S}} 
\newcommand{\cU}{\mathcal{U}} 
\newcommand{\cJ}{\mathcal{J}}
\newcommand{\cX}{\mathcal{X}}
\newcommand{\cY}{\mathcal{Y}}
\newcommand{\cZ}{\mathcal{Z}}
\newcommand{\cT}{\mathcal{T}}
\newcommand{\cV}{\mathcal{V}}
\newcommand{\cW}{\mathcal{W}}
\newcommand{\cB}{\mathcal{B}}
\newcommand{\cR}{\mathcal{R}}
\newcommand{\cH}{\mathcal{H}}

\newcommand{\PGL}{\textup{PGL}}
\newcommand{\AGL}{\textup{AGL}}
\newcommand{\GL}{\textup{GL}}
\newcommand{\SL}{\textup{SL}}
\renewcommand{\O}{\textup{O}}
\newcommand{\U}{\textup{U}}
\newcommand{\SO}{\textup{SO}}
\newcommand{\SU}{\textup{SU}}

\newcommand{\fA}{\mathscr{A}}
\newcommand{\fC}{\mathscr{C}}
\newcommand{\fG}{\mathscr{G}}
\newcommand{\fS}{\mathscr{S}}

\begin{frontmatter}


\title{Functionality-driven edge centrality in social networks}

\author[label1]{Laia Adell}
\author[label1,label2]{Elisenda Molina}
\author[label1,label2]{Juan Tejada}

\affiliation[label1]{organization={Dpto. de Estad\'\i stica e Investigación Operativa, Universidad Complutense de Madrid},
            addressline={Plaza de Ciencias 3, Ciudad Universitaria},
            city={Madrid},
            postcode={28040},
             country={Spain}}

\affiliation[label2]{organization={Instituto de Matemática Interdisciplinar (IMI), Universidad Complutense de Madrid},
            addressline={Plaza de Ciencias 3, Ciudad Universitaria},
            city={Madrid},
            postcode={28040},
            country={Spain}}



\begin{abstract}
Network functionality remains a critical yet understudied dimension in social network analysis, leaving a key gap in edge evaluation as traditional metrics rely strictly on topology. To address this, we present a cooperative game-theoretic framework integrating functionality with strategic interests through the edge $v$-Shapley centrality family. We provide a decomposition of these metrics into connection and intermediation components. Focusing on attachment (cost-sharing) and message (information) centralities, we extend both to node-weighted scenarios. Applications to the 9/11 covert network and the Madrid Metro network show that modelling network functionality provides a significantly richer evaluation of link importance than purely structural approaches.
\end{abstract}


\end{frontmatter}

\section{Introduction}\label{sec1}

In social network analysis, a social network is defined as a structure consisting of interconnected individuals. Conventionally, this structure is modelled as a graph in which nodes represent the various individuals and edges symbolize the relationships between them. In this context, the motivations of individuals within a network for forming connections are complex; thus, whether an edge is established depends entirely on their underlying purpose. For instance, these individual goals can range from exchanging messages or forming groups to building strategic connections aimed at collectively bearing a shared cost. Modelling this diversity of individual motivations is essential yet challenging, and its omission leaves a critical gap in the formal understanding of networks. When network members share a collective objective, which we refer to as the network's functionality, analysing the role of edges in achieving this purpose becomes essential, as edges facilitate cooperation among individuals to help them reach their goals.

Although the study of edge centrality has experienced significant growth in recent years, the literature has historically focused primarily on node centrality. To quantify edge centrality, various node-inspired measures have been proposed, such as shortest-path betweenness \citep{girvan2002community,brandes2008variants}, random paths \citep{de2012novel} and generalizations of closeness and degree centrality \citep{brohl2022straightforward}. Additionally, spectral approaches based on the line graph matrix \citep{huang2019eigenedge, estrada2005subgraph,de2020edge}, spanning tree-based metrics \citep{teixeira2013spanning,mavroforakis2015spanning}, and game-theoretic measures to identify bridging edges \citep{huang2017importance} or define Shapley-type betweenness \citep{szczepanski2012new} have also been developed. However, all these approaches consider the network topology or structure exclusively, overlooking information regarding its functionality or the contextual purpose that drives node connections.

To overcome this limitation, functionality-based definitions of node centrality \citep{grofman1982game,gomez2003centrality,lopez2023position} have demonstrated that network functionality can be rigorously incorporated via cooperative game theory. Following this line of research and building upon the edge ranking method proposed by \citet{algaba2024connection}, this paper proposes a family of edge centrality measures, known as $v$-Shapley centrality measures, that explicitly incorporate network functionality. This determines the relevance of an edge based on its ability to facilitate cooperation between nodes in order to achieve their complex interests.

We demonstrate that every $v$-Shapley edge centrality measure can be decomposed into two distinct components that capture different capacities: connectivity and intermediation, in line with the framework of \citet{gomez2003centrality}. This provides a deeper understanding of the structural behaviour of the edge.

Furthermore, we focus our analysis on two centrality measures driven by functionality: attachment edge centrality and message edge centrality. The former assesses the importance of an edge in enabling node cooperation to address a shared cost, while the latter evaluates its role in facilitating the transmission of information across the network. We then extend them to scenarios where initial weights or importance are assigned to nodes. Finally, we apply these measures to two real-world networks: the 9/11 covert network and the Madrid Metro system, highlighting the key differences between purely topological metrics and those that explicitly incorporate network functionality.

The remainder of this paper is organized as follows: Section~\ref{Preliminaries} introduces the essential concepts of graph theory and cooperative game theory. These will be used, respectively, to model the structure and functionality of social networks. Section~\ref{Centrality_Measures} presents the proposed family of edge centrality measures, examining their structural decomposition. Section~\ref{AttachmentMessagesCentrality} investigates attachment and message centrality, providing their weighted versions. Finally, Section~\ref{Application} presents the empirical analysis of the real-world networks.

\section{Preliminaries} \label{Preliminaries}

The following section introduces and explains the methodology used throughout this paper.
        
\subsection{Graph theory: modelling social structures}

To study the social network under consideration, we use graph theory to model the structural connections between individuals.

Let $\Gamma = (N,E)$ be an undirected graph without loops and without parallel edges, where $N = \{1,2,\dots, n\}$  is the set of $n$ nodes and $E$ is the set of $m$ edges $E\subseteq \{\{i,j\}\, |\, i,\, j\in N, \, i\neq j\}$. Let $\cG^N$ be the class of all undirected graphs with no self-loops or parallel edges that have $N$ as the set of nodes. We shall say that the subgraph induced by a set $S\subseteq N$ is $\Gamma_S:= (S, E[S])$, where $E[S]:=\{\{h,k\}\in E\, |\, h,\, k\in S\}$, and the subgraph induced by a set $L\subseteq E$ is $\Gamma_L:=(N[L],L)$, where $N[L]:=\{i\in N\,|\, i\in \cup _{e \in L}\,e\}$.

A path between nodes $i_1$ and $i_r$ is a sequence of nodes, $(i_1,\dots,i_r)$, with $r\geq 2$, and edges, $(e_1,e_2,\dots,e_{r-1})$ such that $e_h = \{i_h,i_{h+1}\}\in E$, for all $h = 1,\dots,r-1$. In that case, the length of the path between $i_1$ and $i_r$ is $r-1$. The distance $d(i,j)$ between two nodes $i,\, j\in N$ is defined as the minimum length of a path from $i$ to $j$. A graph $\Gamma$ is said to be connected if there exists a path between any pair of nodes $i,j \in N$; otherwise, it is not connected. To simplify notation, we will say that a set of nodes $S\subseteq N$ is connected if $\Gamma_S$ is connected. Similarly, a set of edges $L\subseteq E$ is said to be connected if $\Gamma_L$ connected.

The connectivity relation partitions the set of nodes $N$ of the graph into connected components, such that two nodes are in the same connected component if and only if they are connected by a path. We define the set of connected components of $\Gamma$ as $\cK (\Gamma)$. For simplicity, we shall define $\cK(S)$ as the set of connected components of $\Gamma_S$, for all $S\subseteq N$, and $\cK(L)$ as the set of connected components of $\Gamma_L$, for all $L\subseteq E$.

\subsection{Cooperative games: modelling network functionality}

The functionality of a network reflects the underlying interests of those involved, such as transmitting information, sharing collective costs or forming groups. It therefore depends heavily on cooperation between agents to fulfil that shared objective. Under this assumption, when collaboration is constrained by network structure, edges play the primary role in enabling or preventing cooperation. Thus, the importance or centrality of each edge is determined by its impact on this collaboration to achieve overall functionality. This scenario can be modelled using cooperative games, often referred to as coalitional games, where each edge is assigned its contribution to the final outcome based on the Shapley value.

A cooperative game (with transferable utility) is a pair $(N,v)$, where $N = \{1,\dots,n\}$ is a set of $n$ players and $v:2^N \to \RR$ is the game characteristic function. Subsets of $N$ are called coalitions, and the characteristic function assigns to each coalition $S\subseteq N$ a real number $v(S)$, which is the maximum utility that the players in $S$ can be guaranteed to obtain, regardless of what the other players do, such that $v(\{\varnothing\})=0$. Let $G^N$ be the class of all cooperative games with the set $N$ as the set of players. 

A game $(N,v)$ is said to be symmetric if $v(S) = f(s)$, where $f$ is a real-valued function depending only on the size of $S$, $|S|=s$. A symmetric game is superadditive if $f(m+n) \geq f(m) + f(n)$ for all $m, n \in \mathbb{N}$ such that $m + n \le \vert{}N\vert{}$, meaning players have an incentive to cooperate. $(N,v)$ is said to be zero-normalised if $v(\{i\})= 0$ for all $i\in N$. We will define $G_0^N$ as the subclass of all zero-normalised games in $G^N$.

The class $G^N$ is a vector space with dimension $2^{n}-1$, so we can find a basis for it. For instance, given the unanimity game $u_S\in G^N$:
$$u_S(T) =
\begin{cases}
1 & \text{if } S \subseteq T \\
0 & \text{otherwise}
\end{cases} \quad \text{for all } S\in 2^N\setminus\{ \varnothing\},$$
it can be proved that $\{u_S \,|\,S\in 2^N\setminus\{ \varnothing\}\}$ is a basis of $G^N$. Therefore, each $v\in G^N$ can be expressed as follows:
\begin{equation*}
    v = \sum_{S\in 2^N\setminus\{ \varnothing\}}\lambda_S(v) \, u_S,
\end{equation*}
with $\{\lambda_S(v)\}_{\varnothing \neq S \subseteq N}$ being the Harsanyi dividends of the game $v$ \citep{shapley1953value}:
\begin{equation}\label{defi_dividendos_harsanyi}
    \lambda_S(v) = \sum_{T\subseteq S}(-1)^{|S|-|T|}\,v(T),
\end{equation}

A value $\varphi$ for cooperative games is a function that assigns each game $(N,v)\in G^N$ a vector $\varphi(N,v)\in \RR^n$, where $\varphi_i(N,v)\in\RR$ represents the value of player $i\in N$. \cite{shapley1953value} defined the Shapley value as follows:
\begin{equation}\label{def: Shapley Value}
        \phi_i(N,v) = \sum_{S\subseteq N\setminus\{i\}}\frac{s!(n-s-1)!}{n!} ( v(S\cup \{i\})-v(S)), \, i\in N. 
\end{equation}
An alternative expression for the Shapley value in terms of the Harsanyi dividends is:
\begin{equation}\label{def: Shapley Value Harsanyi}
    \phi_i(N,v) = \sum_{i\in S\in 2^N\setminus\{\varnothing\}} \frac{\lambda_S(v)}{|S|}.
\end{equation}

The following section will look at examples of symmetric coalitional games that can be used to model the functionality of the network.

\section{The family of $v$-Shapley edge centrality measures} \label{Centrality_Measures}

Edge centrality is a measure used in graph theory and social network analysis that quantifies the relative importance or impact of a connection within a network. Formally, an edge centrality measure for social networks with symmetric relations is an assignment that associates to each undirected graph $\Gamma = (N,E)\in \cG^N$ a vector $\sigma(\Gamma)\in \RR^m$, where $\sigma_e(\Gamma)\in \RR$ represents the importance of edge $e$, with $e\in E$. Some examples of edge centrality are betweenness edge centrality \citep{girvan2002community}, closeness edge centrality or degree edge centrality \citep{brohl2022straightforward}. However, these measures do not consider the functionality or context of the network, and new definitions of centrality could enhance the analysis.

Following \cite{gomez2003centrality} and \cite{lopez2023position}, a game-theoretical centrality measure that considers the functionality of the network is proposed. Using a cooperative game to model functionality allows each node to be viewed as a player with an interest in cooperating with the other nodes to achieve the network's common goal.

Let us consider a social network  $\Gamma = (N,E)$ whose purpose has been modelled via a cooperative game $(N,v)\in G_0^N$, with $v$ being super-additive, symmetric and zero-normalised. Super-additivity is assumed to ensure that individuals have an incentive to cooperate with one another. In line with the approach taken in \cite{gomez2003centrality}, we will consider symmetric games to ensure homogeneity at the nodes and guarantee that the model only captures the network's functionality. This will enable us to evaluate the topological position of each edge based on the this functionality. Finally, zero-normalisation is required to ensure that the value of the link game \citep{borm1992position}, introduced below, for the empty set is zero. Under this scenario, we propose a new concept of game-theoretical centrality measure as follows:

\begin{definition} Let $\Gamma=(N,E)\in {\cal G}^N$ and $(N,v)\in G^N_0$ be a super-additive, symmetric and zero-normalised game. We define the $v$-Shapley edge centrality, $\sigma^v(\Gamma)\in \RR^m$, as
\begin{equation} \label{Centralidad Shapley}
    \sigma^v_e(\Gamma) := \phi_e(E,w_v^E), \quad \forall e \in E,
\end{equation}
where $\phi$ is the Shapley value defined in (\ref{def: Shapley Value}) and $w_v^E$ is the link game \citep{borm1992position} defined as:
\begin{equation} \label{defi_link game}
    w_v^E (L)=\sum_{T\in \cK(L)}v(T), \quad \forall L\subseteq E.
\end{equation}
\end{definition}

\begin{remark}
    Note that the edge centrality measure defined in (\ref{Centralidad Shapley}) is in fact a family of centrality measures, as a game-theoretic metric will be derived for each $v$. For the sake of simplicity in notation, when we refer to $v$-Shapley centrality of edges, we mean any member of this family, unless a particular game is specified.
\end{remark}

We now present four symmetric coalitional games \citep{owen1986values, gomez2003centrality} designed to model different forms of network functionality: sharing the collective costs of a joint project (attachment game), transmitting messages between individuals (message game), forming groups of two or more actors (conference game), and reaching mutual agreement through voting (simple majority game).

\begin{itemize}
    \item \emph{Attachment game} \citep{skibski2019attachment}: $(N,v_a)$, models the incentive of nodes to cooperate in bearing the collective costs of a joint project, which is given by $v_a(S) = 2(s-1)$, for all $S\subseteq N$. The resulting centrality metric, $\sigma^{v_a}(\Gamma)$, assesses the importance of an edge \(e \in E\) strictly in terms of its ability to enable shared cost coverage.

    \item \emph{Message game}: $(N,v_m)$, counts the number of messages that can be sent between pairs of individuals and is defined as $v_m(S) = 2 \binom{s}{2} = s^2 - s$, for all $S\subseteq N$. The corresponding metric, $\sigma^{v_m}(\Gamma)$, evaluates the centrality of any edge $e \in E$ based on its role in facilitating information flow.

    \item \emph{Conference game}: $(N, v_c)$, counts the number of subsets in $S$ with set cardinality greater than $1$ and is defined as $v_c(S) = 2^s-s-1$, for all $S\subseteq N$. The corresponding metric, $\sigma^{v_c}(\Gamma)$, evaluates the centrality of any edge $e \in E$ based on its role in facilitating the creation of these subsets.

    \item \emph{Simple majority game}: $(N,v_s)$, models the decision-making power of agents by requiring a simple majority of votes for a coalition to win. It is defined as $v(S) = 1$, if $s\geq \lfloor n/2\rfloor + 1$, and $v(S) = 0$, otherwise (where $n = |N|$ and $s = |S|$). The corresponding metric, $\sigma^{v_s}(\Gamma)$, measures the ability of a link to act as a decisive element that enables or blocks the formation of majorities.
\end{itemize}

It is worth noting that alternative definitions of centrality are also possible, either by considering a convex linear combination of the aforementioned metrics or by formulating other coalitional games that model different network functionalities.

\begin{figure}[htbp]
    \centering
    \begin{tikzpicture}[
            node distance={2cm}, 
            main/.style = {draw, circle, fill=white, inner sep=1.5pt},
            scale=1, 
            transform shape
        ] 
            \node[main] (1) at (-2.5,0) {1};
            \node[main] (2) at (-1,0) {2};
            \node[main] (3) at (0,1) {3};
            \node[main] (4) at (1,0) {4};
            \node[main] (5) at (0,-1) {5};
            \node[main] (6) at (0,0) {6};

            \draw[thick] (1) -- (2);
            \draw[thick] (2) -- (3);
            \draw[thick] (3) -- (4);
            \draw[thick] (4) -- (5);
            \draw[thick] (5) -- (2);
            \draw[thick] (6) -- (2);
            \draw[thick] (6) -- (3);
            \draw[thick] (6) -- (4);
            \draw[thick] (6) -- (5);

        \end{tikzpicture}
        \vspace{0.2cm}
        \caption{Graph for Example \ref{example: Differences v-Shapley}.}
        \label{fig:Differences v-Shapley}
\end{figure}
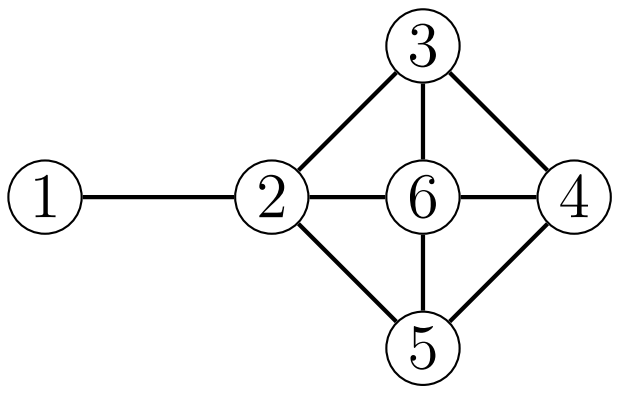

\begin{example}\label{example: Differences v-Shapley}
We now illustrate the differences between using different coalitional games to model the network functionality. Consider the graph in Figure~\ref{fig:Differences v-Shapley}, for which $v$-Shapley centrality has been calculated using the attachment, message, conference and simple majority games. Table~\ref{tab: Differences v-Shapley} illustrates how edge centrality rankings shift dynamically depending on the underlying game's objective. While edge $\{1,2\}$ dominates in terms of shared costs ($\sigma^{v_a} = 20.00\%$), information transmission ($\sigma^{v_m} = 23.41\%$), and group creation ($\sigma^{v_c} = 31.62\%$), it becomes secondary under the simple majority game ($\sigma^{v_s} = 6.47\%$), which instead favours edges incident to node $6$ due to their critical role in forming simple majority coalitions.

Furthermore, the attachment game exhibits notable differences compared to the message and conference games. Under attachment centrality, the peripheral edges $\{2,3\}$, $\{3,4\}$, $\{4,5\}$, and $\{2,5\}$ are rendered indistinguishable ($\sigma^{v_a} = 10.40\%$), despite $\{2,3\}$ and $\{2,5\}$ being directly adjacent to the edge $\{1,2\}$; by contrast, the message and conference centralities assign greater importance to the edges $\{2,3\}$ and $\{2,5\}$ ($\sigma^{v_m} = 10.64\%$, $\sigma^{v_c} = 9.83\%$) than to edges $\{3,4\}$ and $\{4,5\}$ ($\sigma^{v_m} = 9.44\%$, $\sigma^{v_c} = 8.58\%$). A similar pattern holds for the edges incident to node $6$, where the attachment game assigns equal importance across these links ($\sigma^{v_a} = 9.60\%$). Conversely, the message and conference games successfully capture their underlying topological distinctions, granting edge $\{2,6\}$, which is also adjacent to $\{1,2\}$, higher importance ($\sigma^{v_m} = 10.07\%$, $\sigma^{v_c} = 8.88\%$) than even the peripheral edges $\{3,4\}$ and $\{4,5\}$. Among all measures, the conference game yields the most polarised distribution, with edge $\{1,2\}$ monopolising $31.62\%$ of the total network value.  

Overall, these shifts show that purely structural metrics cannot capture functional importance, which changes significantly depending on the cooperative scenario.
\end{example}

\begin{table}[h]
\centering
\resizebox{\textwidth}{!}{
\begin{tabular}{@{}ccccc@{}}
\toprule
\textbf{Edges} & $\sigma^{v_a}(\Gamma)$ & $\sigma^{v_m}(\Gamma)$ &  $\sigma^{v_c}(\Gamma)$ &  $\sigma^{v_s}(\Gamma)$\\ 
\midrule
$\{1,2\}$ & 2.00 (20.00\%) & 7.02 (23.41\%) & 18.02 (31.62\%)& 0.06 (6.47\%) \\
$\{2,3\}, \{2,5\}$ & 1.04 (10.40\%) & 3.19 (10.64\%) & 5.60 (9.83\%)& 0.12 (12.42\%)\\
$\{3,4\}, \, \{4,5\}$ & 1.04 (10.40\%) & 2.83 (9.44\%) & 4.89 (8.58\%) & 0.10 (10.28\%)\\
$\{2,6\}$ & 0.96 (9.60\%) & 3.02 (10.07\%) & 5.06 (8.88\%) & 0.15 (14.68\%) \\
$\{3,6\}, \, \{5,6\}$ & 0.96 (9.60\%) & 2.64 (8.81\%) & 4.32 (7.58\%)& 0.12 (11.82\%)\\
$\{4,6\}$ & 0.96 (9.60\%) & 2.62 (8.72\%) & 4.28 (7.52\%)& 0.10 (9.80\%)\\
\bottomrule
\end{tabular}%
}
\caption{Edge centrality measures from Example \ref{example: Differences v-Shapley} using the attachment, message, conferences, and simple majority games, along with their respective relative centralities for comparison.}
\label{tab: Differences v-Shapley}
\end{table}

We will focus on two games that are fundamental to the analysis of social network functionality, the attachment game and the message game, as they formalise two essential operational dimensions of network links: cost sharing and information transmission. The study shown in Section \ref{AttachmentMessagesCentrality} will therefore focus on attachment edge centrality, $\sigma^{v_a}(\Gamma)$, and message edge centrality, $\sigma^{v_m}(\Gamma)$.

\subsection{Connection and intermediation: A $v$-Shapley centrality decomposition} \label{Descomposicion}

Following the approach set out in \citet{gomez2003centrality} and \citet{lopez2023position}, in this subsection, we will split this measure into two components that assess the distinct capabilities of each edge in the network: its ability to connect nodes, and its ability to act as an intermediary between them.

Firstly, we introduce notation and concepts given in \cite{dietzenbacher2017decomposition}. Let $R \subseteq 2^N \setminus \{\varnothing\}$. A subgraph $\Gamma_L = (N[L], L)$ is said to be $R$-connecting if it connects $R$. Moreover, $\Gamma_L$ is a minimal $R$-connecting subgraph if no other subgraph $\Gamma_{L'} = (N[L'], L')$ with $L' \subsetneq L$ connects $R$. We shall denote by $\cM_\Gamma^E(R)$ the set of minimal $R$-connecting subgraphs and by $\cE_\Gamma(R)=\{L_1^R,\dots, L_{q_R}^R\}$ the set of edge coalitions that define them. Furthermore, given $\cL \subseteq \cE_\Gamma(R)$, we denote by $E[\cL]:= \cup_{L\in\cL}L$.

In \cite{dietzenbacher2017decomposition}, the following expression is given for the Shapley value of an edge in the link game:
\begin{equation}\label{descomposicion_dietzenbacher}
    \phi_e(E,w_v^E) = \sum_{R\in 2^N\setminus \{\varnothing\}} \lambda_R(v) \sum_{\substack{\cL\subseteq \cE_\Gamma(R)\\ e\in E[\cL]}}(-1)^{|\cL|+1} \frac{1}{|E[\cL]|},
\end{equation}
where $\lambda_R(v)$ is the Harsanyi dividend of coalition $R$ for the underlying game $v$. Building on this expression, we propose the following $v$-Shapley centrality measure decomposition:
\begin{multline}\label{descomposicion}
        \sigma_e^v(\Gamma) = \phi_e(E,w_v^E) = \sum_{\substack{R\in 2^N\setminus \{\varnothing\}\\  e\in \bar{E}[R]}} \lambda_R(v) \sum_{\substack{\cL\subseteq \cE_\Gamma(R)\\ e\in E[\cL]\\ }} (-1)^{|\cL|+1} \frac{1}{|E[\cL]|}+ \\
     + \sum_{\substack{R\in 2^N\setminus \{\varnothing\}\\  e\notin \bar{E}[R]}} \lambda_R(v) \sum_{\substack{\cL\subseteq \cE_\Gamma(R)\\ e\in E[\cL]}} (-1)^{|\cL|+1} \frac{1}{|E[\cL]|},
\end{multline}
where $\bar{E}[R]:=\{e\in E \mid R\cap e \neq \varnothing\}$ is the set of edges having at least one endpoint in $R$. In particular, an edge $e$ captures part of the dividend $\lambda_R(v)$ through two mutually exclusive roles: connection, when one of its endpoints belongs to $R$, or intermediation, if neither endpoint belongs to $R$ but $e$ lies on a minimal $R$-connecting subgraph that links $R$. This formulation accounts for all minimal $R$-connecting subgraphs rather than restricting itself to minimum ones.

Under this decomposition, the expression (\ref{descomposicion}) can can be interpreted as the sum of two sub-measures, $\sigma_e^{v-CONN}(\Gamma)$ and $\sigma_e^{v-INTER}(\Gamma)$, which asses the edge ability to connect nodes or intermediate between nodes, respectively:
\begin{equation*}
\begin{split}
    \sigma_e^{v-CONN}(\Gamma) &= \sum_{\substack{R\in 2^N\setminus \{\varnothing\}\\  e\in \bar{E}[R]}} \lambda_R(v) \sum_{\substack{\cL\subseteq \cE_\Gamma(R)\\ e\in E[\cL]\\ }} (-1)^{|\cL|+1} \frac{1}{|E[\cL]|},\\
    \sigma_e^{v-INTER}(\Gamma) &= \sum_{\substack{R\in 2^N\setminus \{\varnothing\}\\  e\notin \bar{E}[R]}} \lambda_R(v) \sum_{\substack{\cL\subseteq \cE_\Gamma(R)\\ e\in E[\cL]\\ }} (-1)^{|\cL|+1} \frac{1}{|E[\cL]|}.
\end{split}
\end{equation*}

This decomposition is illustrated below, highlighting the dual role of edges as connectors and intermediaries, and analysing how creating a cycle alters these two dimensions.

\begin{example}\label{descomposicion_contraejemplo}
    The results in Table~\ref{tab:descomposicion_contraejemplo} illustrate the contrasting mechanics of the attachment and message edge centrality when a cycle is introduced into a chain graph of 6 nodes, as shown in Figure~\ref{descomposicion}. 
    
    Under the attachment game ($v_a$), total centrality in the initial chain graph $\Gamma^C$ is uniformly distributed ($20.00\%$ per edge), although inner edges rely on intermediation ($\sigma^{v_a-INTER} = 33.33\%$) to match the connection capacity of terminal edges. Adding the edge $\{2, 5\}$ creates a structural bypass, with $\{2, 5\}$  immediately absorbing the largest share of intermediation ($\sigma^{v_a-INTER} = 40.71\%$), thereby reducing the intermediation role of the former central edge $\{3,4\}$ from $33.33\%$ to $12.14\%$
    
    On the other hand, the message game ($v_m$) displays a complete ranking reversal when a cycle is created. In $\Gamma^C$, the central edge $\{3,4\}$ dominates overall centrality ($\sigma^{v_m} = 24.67\%$) due to shortest-path traffic. Note that message edge centrality increases monotonically from the terminal edges toward the central ones in the chain. Once edge $\{2,5\}$ provides alternative routing, terminal edges $\{1,2\}$ and $\{5,6\}$ emerge as the most central links overall ($\sigma^{v_m} = 23.73\%$), as they remain strictly indispensable for incorporating leaf nodes into messaging coalitions. Meanwhile, $\{2,5\}$ captures $38.32\%$ of the network's total intermediation, confirming that $v$-Shapley centrality effectively isolates the functional shifts induced by topological shortcuts.
\end{example}

\begin{figure}[htbp]
    \centering
    \begin{tikzpicture}[
        main/.style = {draw, circle, fill=white, inner sep=2pt, minimum size=18pt},
        node distance = 1.5cm,
        thick
    ] 
        \node[main] (1) at (0,0) {1};
        \node[main] (2) at (1.5,0) {2};
        \node[main] (3) at (2.5,1) {3};
        \node[main] (4) at (4.0,1) {4};
        \node[main] (5) at (5.0,0) {5};
        \node[main] (6) at (6.5,0) {6};

        \draw (1) -- (2);
        \draw (2) -- (3);
        \draw (3) -- (4);
        \draw (4) -- (5);
        \draw (5) -- (6);
        \draw[dashed, color=blue!80!black] (2) -- (5); 
    \end{tikzpicture}
    \caption{Graph for Example~\ref{descomposicion_contraejemplo} after adding the shortcut edge $\{2,5\}$ (dashed).}
    \label{fig:descomposicion} 
\end{figure}
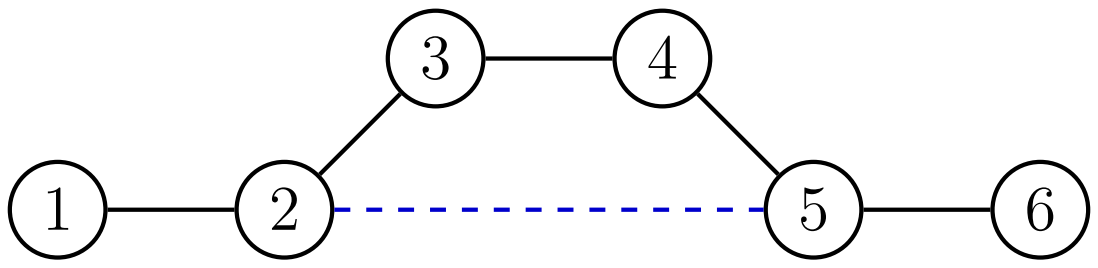

\begin{table}[htbp]
    \centering
    \resizebox{\textwidth}{!}{%
    \begin{tabular}{@{}c ccc ccc @{}}
        \toprule
        & \multicolumn{3}{c}{\textbf{Chain Graph}, $\Gamma^C$} & \multicolumn{3}{c}{\textbf{Graph with Cycle $\{2,5\}$}, $\Gamma$} \\
        \cmidrule(lr){2-4} \cmidrule(lr){5-7}
        \textbf{Edges} & $\sigma^{v}(\Gamma^C)$ & $\sigma^{v-CONN}(\Gamma^C)$ &$\sigma^{v-INTER}(\Gamma^C)$ & $\sigma^{v}(\Gamma)$ & $\sigma^{v-CONN}(\Gamma)$ &$\sigma^{v-INTER}(\Gamma)$\\
        \midrule
        \textbf{Attachment game}, $v_a$ & & & & & & \\
        $\{1,2\},\, \{5,6\}$ & 2.00 (20.00\%) & 2.00 (27.28\%) & 0.00 (0.00\%) & 2.00 (23.53\%) & 2.00 (26.07\%) & 0.00 (0.00\%) \\
        $\{2,3\},\, \{4,5\}$ & 2.00 (20.00\%) & 1.33 (18.14\%) & 0.67 (33.33\%) & 1.50 (17.65\%) & 1.17 (15.25\%) & 0.33 (23.53\%) \\
        $\{3,4\}$            & 2.00 (20.00\%) & 1.33 (18.14\%) & 0.67 (33.33\%) & 1.50 (17.65\%) & 1.33 (17.34\%) & 0.17 (12.14\%) \\
        $\{2,5\}$            & -- & -- & -- & 1.50 (17.65\%) & 0.93 (12.13\%) & 0.57 (40.71\%) \\
        \midrule
        \textbf{Messages game}, $v_m$ & & & & &  \\
        $\{1,2\},\, \{5,6\}$ & 4.57 (15.23\%) & 4.57 (18.43\%) & 0.00 (0.00\%) & 5.87 (23.73\%) & 5.87 (25.62\%) & 0.00 (0.00\%) \\
        $\{2,3\},\, \{4,5\}$ & 6.73 (22.43\%) & 5.16 (20.82\%) & 1.57 (30.13\%) & 4.50 (18.19\%) & 3.80 (16.59\%) & 0.70 (21.80\%) \\
        $\{3,4\}$            & 7.40 (24.67\%) & 5.33 (21.50\%) & 2.07 (39.73\%) & 4.00 (16.17\%) & 3.57 (15.58\%) & 0.43 (13.40\%) \\
        $\{2,5\}$            & -- & -- & -- & 5.27 (21.31\%) & 4.04 (17.62\%) & 1.23 (38.32\%) \\
        \bottomrule
    \end{tabular}%
    }
    \caption{$v$-Shapley centrality values and connection/intermediation decomposition for Example~\ref{descomposicion_contraejemplo}. The left section corresponds to the 6-node chain graph, while the right section displays the results after adding edge $\{2,5\}$ to create a cycle.}
    \label{tab:descomposicion_contraejemplo}
\end{table}

Section~\ref{Application} provides further insight into this decomposition by applying it to real-world networks.

\section{The attachment and message edge centrality}\label{AttachmentMessagesCentrality}

In what follows, we thoroughly examine attachment edge centrality and message edge centrality. To better understand their underlying behaviour, we establish closed-form expressions in trees. Furthermore, given the possibility of extending the analysis of edge centrality to situations where nodes have a priori importance, weighted expressions for these two measures of centrality are proposed below.

\subsection{Attachment and message edge centrality in trees} \label{Arboles}

We now derive closed-form expressions for the proposed game-theoretic edge centralities in trees. For attachment centrality, each edge has the same centrality value, as all edges are equally indispensable for maintaining player cooperation when sharing project costs. Conversely, for message centrality, an edge's value depends on the number of shortest paths traversing it, while penalizing longer paths to account for transmission delays:

\begin{itemize}
    \item Attachment centrality in trees: It will be 2-proportional to spanning edge centrality \citep{mavroforakis2015spanning}, that is:
    \begin{equation} \label{Attachment_trees}
        \sigma_e^{v_a}(\Gamma) =  \phi_e(E,w^E_{v_a}) = 2, \, \forall e \in E
    \end{equation}

    \item Messages centrality in trees: It will be 2-proportional to the distance-scaled betweenness centrality defined in \cite{brandes2008variants}:
    \begin{equation} \label{Messages_trees}
        \sigma_e^{v_m}(\Gamma) = \phi_e(E,w_{v_m}^E) = \sum_{\substack{\{s,t\}\subseteq N \\ e\in L^{\{s,t\}}} }\frac{2}{d(s,t)}, \, \forall e\in E.
    \end{equation} 
\end{itemize}

The expression (\ref{Attachment_trees}) for $\sigma_e^{v_a}(\Gamma)$ derives from \citet[Lemma 4, p.99]{lopez2023position}, which states that for every $e\in E$ and every $L\subseteq E\setminus\{e\}$, the marginal contributions in the link game $(E,w^E_{v_a})$ are given by:
        \begin{equation*}
            w^E_{v_a}(L\cup\{e\}) - w^E_{v_a}(L) = \begin{cases}
                0, \text{if there exists a cycle in }L\cup \{e\} \text{ containing } e,\\
                2, \text{otherwise}.
            \end{cases}
        \end{equation*}
As we are working with a cycle-free graph, the marginal contribution of every link to every feasible edge coalition will be $2$, which means that its $v_a$-Shapley centrality takes on that value. 

On the other hand, for the message centrality, if $\Gamma =(N,E)\in \cG^N$ is a tree, for any set $R\subseteq N$ there exists a unique minimal $R$-connecting subgraph; therefore, returning to the expression (\ref{descomposicion_dietzenbacher}), $\cE_\Gamma(R)$ has only one element, which we shall denote by $L^R$. The absence of cycles derives in the following expression, firstly introduced in \cite{borm1992position}:
\begin{equation}\label{descomposicion_dietzenbacher_trees}
    \phi_e(E,w_m^E) = \sum_{\substack{R\in 2^N\setminus \{\varnothing\} \\ e\in L^R }}\lambda_R(v_m) \frac{1}{|L^R|}.
\end{equation}
What is more, in the message game the Harsanyi dividends are non-zero only for pairs of players, i.e, $\lambda_S(v_m) = 2$ if $|R| = 2$, and $\lambda_R(v_m)=0$ otherwise. Therefore, when using message centrality, in expression (\ref{descomposicion_dietzenbacher_trees}) we need only consider coalitions $R$ consisting of pairs of players $\{s,t\}\subseteq N$. In this case, $L^R$ will be precisely the path in the tree connecting that pair of nodes, so $|L^R|=d(s,t)$ and the expression (\ref{Messages_trees}) for $\sigma_e^{v_m}(\Gamma)$ follows.

\subsection{Weighted attachment and message centralities}

We now propose weighted versions of the aforementioned game-theoretic centrality measures to cases where the nodes are not equal a priori, thus enriching the proposed measures with external information. In these games, it is assumed that the nodes in the set $N$ have an initial importance, represented by the vector $\omega = (\omega_1, \dots, \omega_n)\in \RR^n$, where $\omega_i\geq 0$ for all $i\in N$. 

\subsubsection{Weighted attachment centrality}

We first propose a node-weighted version of the attachment game. The attachment game, given by $v(S) = 2(s-1)$, models the distribution of costs of $1$ monetary unit among the $s$ members of a coalition. When node weights are present, rather than paying a fixed cost shared among the coalition members, the cost to be shared will now be $c(S) = \max_{i\in S}\{\omega_i\}, \, \text{for all } S\subseteq N$, as the requirements of the most demanding player in the network must be met. Additionally, the capacity of the members to bear this cost is given by $\sum_{i\in S}\omega_i$. Thus, the proposed weighted version for the attachment game is formulated as follows:
\begin{equation*}
    v^\omega_a(S) := 2\left(\sum_{i\in S}\omega_i - \max_{i\in S}\{\omega_i\}\right).
\end{equation*}
The weighted attachment centrality will be nothing more that the $v^\omega_a$-Shapley edge centrality. 

\subsubsection{Weighted message centrality}

To propose a node-weighted message centrality measure, the weighted message game will be the quadratic measure game \citep{owen1986values}. In the message game, the utility of a coalition is proportional to the number of pairwise messages that can be sent within the coalition. The quadratic measure game $v^\omega_m$ associated with $\omega$ is defined as:
\begin{equation*}
    v^\omega_m(S) := \left(\sum_{i\in S} \omega_i \right)^2 - \sum_{ i\in S}\omega_i^2 = \sum_{\substack{\{i,j\}\subseteq S \\ i\neq j}}2\omega_i\omega_j,\enspace \text{for all } S\subseteq N,
\end{equation*}
where $\omega_i$ accounts for the number of individuals within node $i$, and the product $2\omega_i \omega_j$ counts the total number of possible bidirectional messages between the individuals in node $i$ and node $j$. The weighted message centrality is simply the $v^\omega_m$-Shapley edge centrality.

The following example illustrates the differences between using the unweighted and node-weighted proposed edge centrality measures.

\begin{example}\label{Ex:WeightedCentralities}
    Let the graph in Fugure~\ref{fig:Differences v-Shapley}. Table~\ref{tab: Differences v-Shapley} contrasts the unweighted and node-weighted edge centrality measures across the attachment and message games.
    
    In the unweighted attachment game ($\sigma^{v_a}$), structural symmetry gives identical centrality values for all edges within the triangle $\{1,2,3\}$ ($22.17\%$), whereas the bridge edge $\{3,4\}$ exhibits the highest relative importance ($33.33\%$). The introduction of node weights ($\sigma^{v_a^\omega}$) drastically shifts this distribution: edge $\{1,2\}$ becomes the dominant link in the network, absorbing $51.83\%$ of the total attachment centrality. Conversely, the relative centrality of the bridge edge $\{3,4\}$ decreases significantly to $11.11\%$, indicating that node-weighted functional demands concentrate the cost-sharing burden within nodes $1$ and $2$.
    
    A parallel shift occurs in the message game ($\sigma^{v_m^\omega}$). While the unweighted metric ($\sigma^{v_m}$) identifies edge $\{3,4\}$ as the primary bottleneck ($36.17\%$), incorporating node weights redefines the hierarchy of message transmission. Edge $\{1,2\}$ emerges as the most critical conduit for information transmission, capturing $48.50\%$ of total centrality, while edge $\{3,4\}$ drops to $10.39\%$. This highlights how high node weights can overshadow the structural intermediation role of bridge edges in message-passing processes.
\end{example}

\begin{figure}[htbp]
    \centering
    \begin{tikzpicture}[
            node distance={2cm}, 
            main/.style = {draw, circle, fill=white, inner sep=1.5pt, minimum size=16pt},
            weight/.style = {font=\small, color=blue!80!black}, 
            scale=1, 
            transform shape
        ] 
            \node[main, label={[weight]above:{$\omega_1 = 10$}}] (1) at (-1.5,0.5) {1};
            \node[main, label={[weight]below:{$\omega_2 = 7$}}] (2) at (-1.5,-0.5) {2};
            \node[main, label={[weight]above:{$\omega_3 = 1$}}] (3) at (0,0) {3};
            \node[main, label={[weight]right:{$\omega_4 = 1$}}] (4) at (1.5,0) {4};

            \draw[thick] (1) -- (2);
            \draw[thick] (2) -- (3);
            \draw[thick] (1) -- (3);
            \draw[thick] (3) -- (4);
        \end{tikzpicture}
        \vspace{0.2cm}
        \caption{Graph for Example~\ref{Ex:WeightedCentralities}. Node weights are displayed next to their respective nodes.}
        \label{fig:Weighted Centralities}
\end{figure}
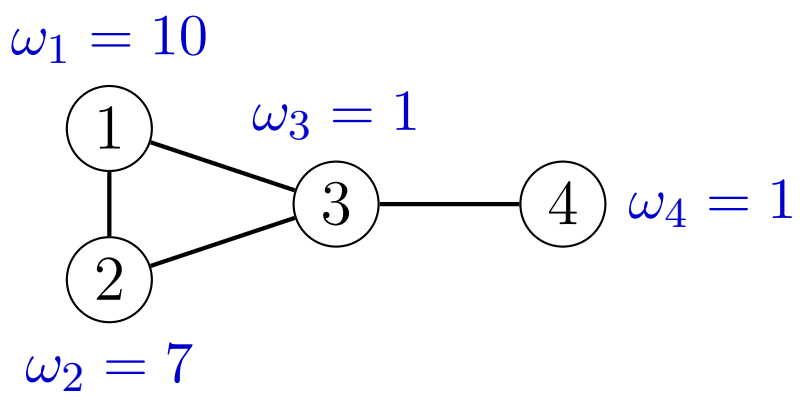

\begin{table}[h]
    \centering
    \small
    \resizebox{\textwidth}{!}{
    \begin{tabular}{@{}c|cc|cc@{}}
    \toprule
    \textbf{Edges} & $\sigma^{v_a}(\Gamma)$ & $\sigma^{v_a^\omega}(\Gamma)$ &  $\sigma^{v_m}(\Gamma)$ &  $\sigma^{v_m^\omega}(\Gamma)$\\ 
    \midrule
    $\{1,2\}$ & 1.33 (22.17\%) & 9.33 (51.83\%) & 2.32 (19.33\%)& 101.86 (48.50\%) \\
    $\{1,3\}$& 1.33 (22.17\%) & 3.35 (18.61\%) & 2.67 (22.22\%)& 45.09 (21.47\%)\\
    $\{2,3\}$& 1.33 (22.17\%) & 3.32 (18.44\%) & 2.67 (22.22\%)& 41.23 (19.63\%)\\
    $\{3,4\}$ & 2.00 (33.33\%) & 2.0 (11.11\%) & 4.34 (36.17\%) & 21.81 (10.39\%)\\
    \bottomrule
    \end{tabular}%
    }
    \caption{Edge centrality measures for Example~\ref{Ex:WeightedCentralities} using the unweighted and node-weighted versions of the attachment and message games, along with their respective relative centralities for comparison.}
    \label{tab: Differences v-Shapley}
\end{table}

\section{Application to real-world networks} \label{Application}

We apply both attachment and message edge centrality, as well as their node-weighted counterparts, to two real-world networks with fundamentally distinct functionalities: the 9/11 covert network and the Madrid Metro network. To provide deeper empirical insights into structural mechanics, we also decompose both metrics into their connection and intermediation components.

\subsection{9/11 covert network}

\begin{figure}[htbp]
  \centering
  \begin{minipage}[c]{0.55\textwidth}
    \centering
    \includegraphics[width=\textwidth]{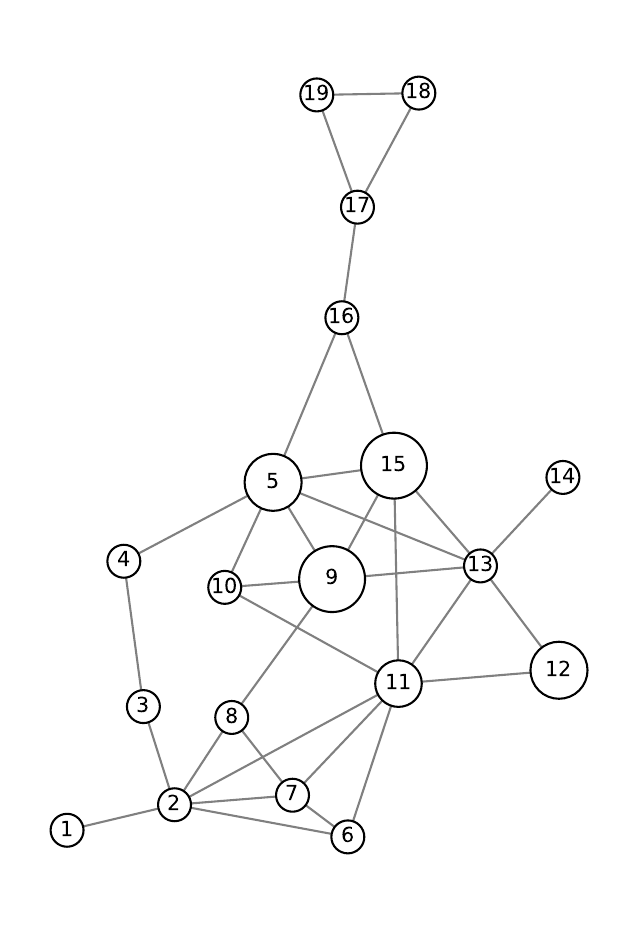} 
  \end{minipage}
  \hfill
  \begin{minipage}[c]{0.43\textwidth}
    \centering
    \small 
    \begin{tabular}{c l}
    ID & Name \\
    \midrule
      1  & Ahmed Alghamdi (1)      \\
      2  & Hamza Alghamdi (1)      \\
      3  & Mohand Alshehri (1)     \\
      4  & Fayez Ahmed (1)         \\
      5  & Marwan Al-Shehhi (3)    \\
      6  & Ahmed Alnami (1)        \\
      7  & Saeed Alghamdi (1)      \\
      8  & Ahmed Al-Haznawi  (1)   \\
      9  & Ziad Jarrah (4)         \\
      10 & Salem Alhazmi (1)      \\
      11 & Nawaf Alhazmi (2)       \\
      12 & Khalid Al-Mihdhar (3)   \\
      13 & Hani Hanjour (1)        \\
      14 & Majed Moqed (1)         \\
      15 & Mohamed Atta (4)        \\
      16 & Abdul Aziz Al-Omari (1)  \\
      17 & Waleed Alshehri (1)     \\
      18 & Satam Suqami (1)        \\
      19 & Wail Alshehri (1)       \\
    \end{tabular}
  \end{minipage}
  \caption{9/11 covert network. On the right, a legend showing the names of each node along with its weight in brackets.}\label{fig: 9/11 Network}
\end{figure}

The 11 September 2001 terrorist attacks (9/11) represent a pivotal event in modern history, involving the hijacking of four airliners by 19 al-Qaeda operatives \citep{kean2002report}. To evaluate edge importance within this operational structure, we apply the proposed methodology to the 9/11 hijacker network, using data compiled by \cite{saavedra2023centrality} from \cite{kean2002report} and \cite{krebs2002uncloaking}. Following \cite{husslage2015ranking}, individual node weights reflect affiliation and radicalisation levels, with Mohamed Atta assigned the highest weight (4) as the primary operational leader. The network is depicted in Figure~\ref{fig: 9/11 Network}, where node sizes are proportional to their weights, as indicated in brackets within the figure legend.

Covert networks, such as the one we are studying, operate under a structural trade-off between communication efficiency and operational secrecy: every additional link enhances information flow while simultaneously increasing total network exposure to law enforcement. Consequently, covert organisations favour topologies that obscure their most critical connections. The attachment game, particularly in its weighted form, captures how covert networks balance connectivity against exposure risks by assigning each coalition the cost of identifying the most important hijacker in terms of node importance.

Table~\ref{tab:911_edge_centrality} presents the results obtained using conventional betweenness centrality and also reports the values for unweighted and node-weighted attachment edge centrality, alongside their connection and intermediation decompositions.

An analysis of betweenness centrality reveals that the most critical edge is $(16,17)$, as it serves as the primary structural bridge in the network. However, this metric offers limited insight from an intelligence or counter-terrorism perspective: removing channel $(16,17)$ merely isolates three peripheral members while leaving the core operational ringleaders fully connected.

Unweighted attachment centrality improves upon this framework by accounting for coalition-building incentives, yet it exhibits a clear limitation: it assigns maximum priority ($2.0$) to all bridge-like and pendant connections, such as $(1,2)$, $(13,14)$, and $(16,17)$, regardless of the strategic importance of the endpoint nodes. Consequently, unweighted metrics under-represent the vital communication channels linking key operational commanders. Nonetheless, the intermediation component highlights internal pathways such as $(2,11)$ and $(5,16)$, while pendant connections derive their score entirely from the connection component, yielding null intermediation.

Finally, weighted attachment edge centrality provides a distinct assessment of the network structure by incorporating node weights that reflect radicalisation levels and leadership roles. The mathematical decomposition into connection and intermediation components clarifies the different structural roles within this weighted topology. The connection component captures channels that sustain overall weighted connectivity, led by edge $(9, 15)$, which connects Ziad Jarrah to Mohamed Atta, the primary coordinator of the attacks. High values in this component indicate links that account for a large share of the direct weighted connectivity between prominent actors. Conversely, the intermediation component isolates the network's structural bridging pathways. Under this measure, while edge $(16,17)$ retains the highest centrality due to its position as a global structural bridge, the remaining top positions are held by internal coordination links between key operatives, such as $(11,13)$, $(5,13)$, and $(11,15)$. 

This analysis demonstrates how embedding heterogeneous node attributes redistributes functional edge centrality, shifting prominence from peripheral connections to inter-leader coordination pathways.

\begin{table}[htbp]
\centering
\small
\setlength{\tabcolsep}{4pt}

\begin{subtable}[t]{0.48\textwidth}
\centering
\begin{tabular}{r l r}
\toprule
& \multicolumn{2}{c}{\textbf{Betweenness Centrality}} \\
\cmidrule(lr){2-3} 
\textbf{\#} & \textbf{Edge} & \textbf{Value}  \\
\midrule
    1  & (16, 17)  & 0.281   \\
    2  & (15, 16)  & 0.202   \\
    3  & (11, 15)   & 0.174   \\
    4  & (2, 11)    & 0.154   \\
    5  & (5, 16)  & 0.148   \\
    6  & (4,5)   & 0.118   \\
    7  & (1, 2)    & 0.105   \\
    8  & (13, 14)   & 0.105   \\
    9  & (17, 18)  & 0.099   \\
    10 & (17, 19)  & 0.099   \\
\bottomrule
\end{tabular}
\caption{Conventional Betweenness Centrality}
\label{tab:grid_betweenness}
\end{subtable}
\hfill
\begin{subtable}[t]{0.48\textwidth}
\centering
\begin{tabular}{r l r r l r}
\toprule
& \multicolumn{2}{c}{\textbf{$\sigma^{v_a}(\Gamma)$}} & & \multicolumn{2}{c}{\textbf{$\sigma^{v_a^\omega}(\Gamma)$}} \\
\cmidrule(lr){2-3} \cmidrule(lr){5-6}
\textbf{\#} & \textbf{Edge} & \textbf{Value} & & \textbf{Edge} & \textbf{Value} \\
\midrule
1  & (1, 2)   & 2.000 &   & (9, 15)  & 3.124 \\
2  & (13, 14) & 2.000 &   & (11, 12) & 2.856 \\
3  & (16, 17) & 2.000 &   & (13, 12) & 2.591 \\
4  & (4, 5)   & 1.406 &   & (5, 9)   & 2.462 \\
5  & (2, 3)   & 1.404 &   & (5, 15)  & 2.412 \\
6  & (3, 4)   & 1.400 &   & (11, 15) & 2.028 \\
7  & (18, 19) & 1.338 &   & (1, 2)   & 2.000 \\
8  & (17, 18) & 1.333 &   & (13, 14) & 2.000 \\
9  & (17, 19) & 1.329 &   & (16, 17) & 2.000 \\
10 & (11, 12) & 1.141 &   & (9, 13)  & 1.691 \\
\bottomrule
\end{tabular}
\caption{Attachment Centrality}
\label{tab:grid_total}
\end{subtable}

\vspace{1.5em} 

\begin{subtable}[t]{0.48\textwidth}
\centering
\begin{tabular}{r l r r l r}
\toprule
& \multicolumn{2}{c}{\textbf{$\sigma^{v_a-CONN}(\Gamma)$}} & & \multicolumn{2}{c}{\textbf{$\sigma^{v_a^\omega-CONN}(\Gamma)$}} \\
\cmidrule(lr){2-3} \cmidrule(lr){5-6}
\textbf{\#} & \textbf{Edge} & \textbf{Value} & & \textbf{Edge} & \textbf{Value} \\
\midrule
1  & (1, 2)   & 2.000 &   & (9, 15)  & 2.831 \\
2  & (13, 14) & 2.000 &   & (11, 12) & 2.708 \\
3  & (18, 19) & 1.338 &   & (13, 12) & 2.414 \\
4  & (3, 4)   & 1.331 &   & (5, 9)   & 2.168 \\
5  & (17, 18) & 1.165 &   & (5, 15)  & 2.132 \\
6  & (17, 19) & 1.163 &   & (1, 2)   & 2.000 \\
7  & (4, 5)   & 1.053 &   & (13, 14) & 2.000 \\
8  & (2, 3)   & 1.049 &   & (11, 15) & 1.467 \\
9  & (13, 12) & 1.045 &   & (3, 4)   & 1.331 \\
10 & (11, 12) & 1.038 &   & (18, 19) & 1.328 \\
\bottomrule
\end{tabular}
\caption{Attachment Connection Centrality}
\label{tab:grid_conn}
\end{subtable}
\hfill
\begin{subtable}[t]{0.48\textwidth}
\centering
\begin{tabular}{r l r r l r}
\toprule
& \multicolumn{2}{c}{\textbf{$\sigma^{v_a-INT}(\Gamma)$}} & & \multicolumn{2}{c}{\textbf{$\sigma^{v_a^\omega-INT}(\Gamma)$}} \\
\cmidrule(lr){2-3} \cmidrule(lr){5-6}
\textbf{\#} & \textbf{Edge} & \textbf{Value} & & \textbf{Edge} & \textbf{Value} \\
\midrule
1  & (16, 17) & 1.067 &   & (16, 17) & 1.067 \\
2  & (2, 11)  & 0.391 &   & (11, 13) & 0.649 \\
3  & (5, 16)  & 0.378 &   & (5, 13)  & 0.593 \\
4  & (2, 3)   & 0.355 &   & (11, 15) & 0.535 \\
5  & (4, 5)   & 0.353 &   & (5, 16)  & 0.506 \\
6  & (15, 16) & 0.347 &   & (11, 10) & 0.505 \\
7  & (11, 13) & 0.339 &   & (9, 13)  & 0.482 \\
8  & (11, 15) & 0.318 &   & (13, 15) & 0.476 \\
9  & (5, 13)  & 0.300 &   & (15, 16) & 0.444 \\
10 & (7, 11)  & 0.269 &   & (2, 11)  & 0.444 \\
\bottomrule
\end{tabular}
\caption{Attachment Intermediation Centrality}
\label{tab:grid_int}
\end{subtable}
\caption{Comparison of the top ten edge centrality rankings in the 9/11 covert network.}
\label{tab:911_edge_centrality}
\end{table}

\subsection{Madrid Metro network}

The Madrid Metro is the backbone of urban mobility in Madrid's Region, Spain, operating across a vast network of lines, transfer stations, and high-density passenger corridors. Unlike covert organizations, where connections are intentionally minimized to prevent detection, public transit networks are explicitly optimized for accessibility, flow distribution, and connectivity. Analysing the Madrid Metro through edge centrality metrics allows us to identify critical links and assess how connection and intermediation mechanisms operate within a large-scale, real-world physical infrastructure. 

\begin{figure}[htbp]
    \centering
    \includegraphics[width=1.0\linewidth]{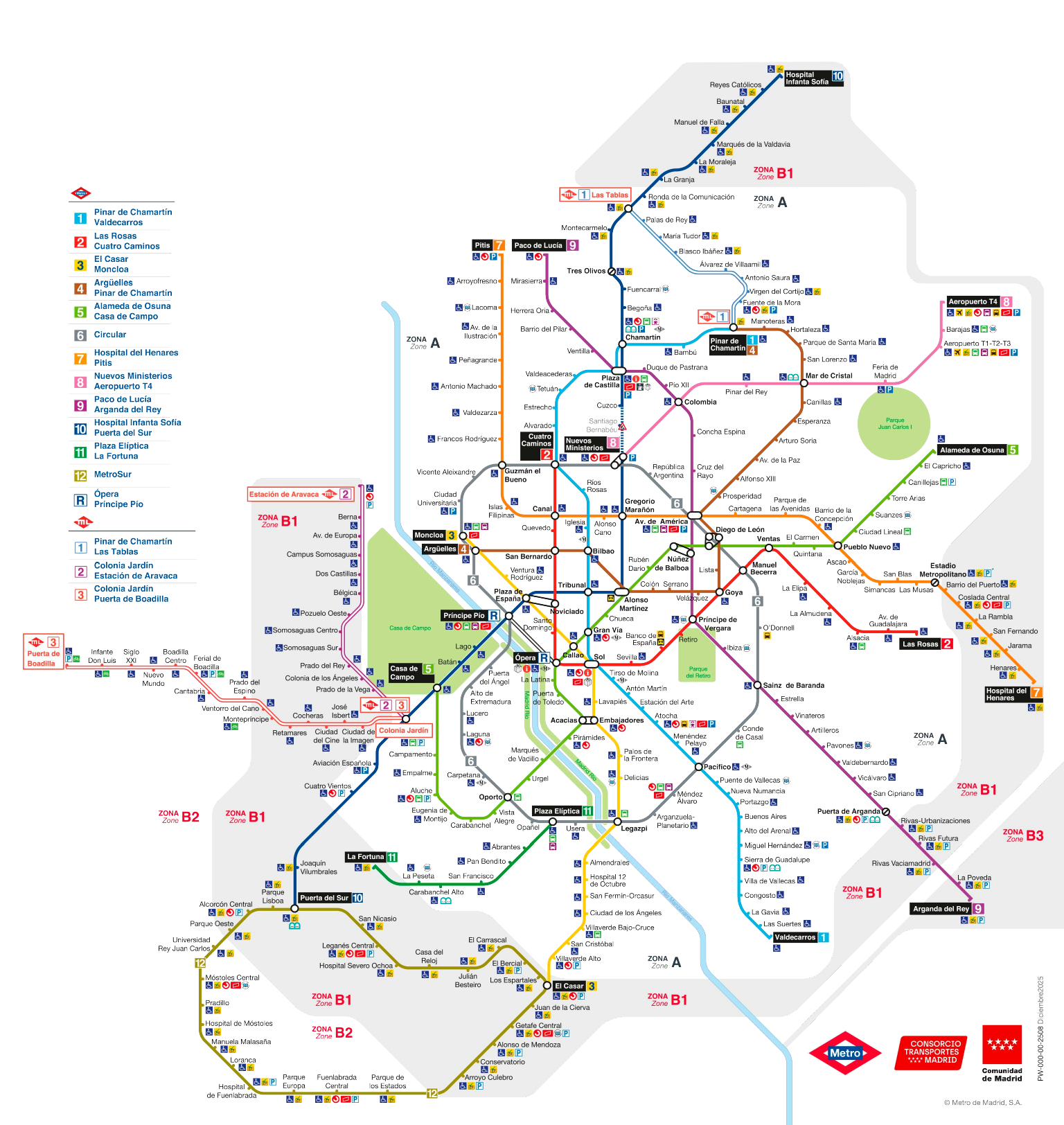}
    \caption{Madrid Metro network. Source: Adapted from the official scheme published by Metro de Madrid S.A. (2025).}
    \label{fig: Madrid Metro}
\end{figure}

Madrid Metro network comprises over 200 stations across 12 main lines. Figure~\ref{fig: Madrid Metro} represents the Madrid Metro network architecture, in which stations are modelled as nodes and consecutive rail links as edges. 

An study of conventional betweenness centrality reveals that the top ten edges with the highest centrality values (Table~\ref{tab:metro_top10_betweenness}) belong predominantly to Line 10 (dark blue), a high-speed arterial corridor connecting suburban municipalities to key financial districts.

\begin{table}[htbp]
\centering
\resizebox{\textwidth}{!}{%
\begin{tabular}{r l c @{\hspace{1.5em}} r l c}
\toprule
\textbf{\#} & \textbf{Edge} & \textbf{Value} & \textbf{\#} & \textbf{Edge} & \textbf{Value} \\
\midrule
1 & Gregorio Marañón -- Alonso Martínez     & 0.241 & 6  & Lago -- Batán                            & 0.169 \\
2 & Gregorio Marañón -- Nuevos Ministerios  & 0.219 & 7  & Cuzco -- Santiago Bernabéu              & 0.167 \\
3 & Alonso Martínez -- Tribunal             & 0.196 & 8  & Casa de Campo -- Batán                   & 0.164 \\
4 & Príncipe Pío -- Lago                    & 0.175 & 9  & Cuzco -- Plaza de Castilla              & 0.161 \\
5 & Nuevos Ministerios -- Santiago Bernabéu & 0.173 & 10 & Avenida de América -- Gregorio Marañón   & 0.159 \\
\bottomrule
\end{tabular}%
}
\caption{Results for conventional betweenness centrality in Madrid Metro network.}
\label{tab:metro_top10_betweenness}
\end{table}

Framing passenger journeys as messages transmitted across nodes makes the message game an ideal framework to model these dynamics. Table~\ref{tab: Metro top10_messages} compares the top ten edges ranked by unweighted message centrality, message connection centrality, and message intermediation centrality against their node-weighted counterparts.

Under unweighted message edge centrality, the top-ranked edges correspond primarily to track segments linking chain subgraphs to the broader network backbone, such as Chamartín–Begoña, Pacífico–Puente de Vallecas and Pueblo Nuevo–Ascao. From a purely topological perspective, these edges act as critical structural channels for passenger traffic moving from peripheral suburbs into the urban core, thereby exhibiting a high intermediation component score.

To incorporate passenger traffic volume into the network model, node weights are assigned based on total annual passenger entries per station in 2025, sourced from Madrid Metro open data. Incorporating passenger weights drastically alters these rankings, redirecting centrality towards high-capacity transit corridors and major multi-modal interchanges, such as Príncipe Pío, Sol, Moncloa, and Plaza de Castilla. Interchanges like Príncipe Pío and Moncloa connect extensive suburban bus terminals to the underground network, while Sol and Nuevos Ministerios serve as high-density hubs linking the metro with the regional commuter rail network. Consequently, incident track segments handle immense daily commuter volumes. 

Decomposing the weighted metric provides further transportation insights. The weighted intermediation component isolates segments that lie on heavily used shortest paths across the network, closely aligning with passenger routing preferences for quick and direct transit. High intermediation scores on corridors such as Príncipe Pío–Lago ($3.464 \times 10^{16}$) and Gregorio Marañón–Alonso Martínez ($2.798 \times 10^{16}$) reflect their role as bridges connecting major urban subnetworks. In contrast, the weighted connection component highlights links that are key to establishing major passenger origin-destination pairs. Under this measure, the segment Moncloa–Argüelles emerges as the most central edge ($1.063 \times 10^{16}$), followed closely by Moncloa–Ciudad Universitaria ($0.524 \times 10^{16}$), a fact that would go unnoticed without this breakdown. This reflects Moncloa's function as the primary regional transit gateway for commuters from north-western Madrid. Moncloa station also provides direct access to the Moncloa University Campus and the historical central districts via Lines 3 and 6. Furthermore, connection centrality also prioritises high-density central connections, including Gran Vía–Sol, Callao–Sol, and the airport link Aeropuerto T-4–Barajas.

This game-theoretic decomposition provides an analytical tool for characterising urban transport infrastructure. By distinguishing between high-volume transit corridors (intermediation) and structural network anchors (connection), the framework allows transport analysts to formally differentiate the distinct functional roles that individual track sections play within the broader metropolitan transit system.

\begin{table}[htbp]
\centering
\resizebox{\textwidth}{!}{%
\begin{tabular}{c l r c c l r}
        \toprule
        \multicolumn{3}{c}{\textbf{Unweighted Metrics}} & \quad & \multicolumn{3}{c}{\textbf{Weighted Metrics}} \\
        \cmidrule(r){1-3} \cmidrule(l){5-7}
        \textbf{\#} & \textbf{Edge} & \textbf{Value} & & \textbf{\#} & \textbf{Edge} & \textbf{Value} \\
        \midrule

        \multicolumn{3}{c}{\textbf{Messages centrality, $\sigma^{v_m}$}} & & \multicolumn{3}{c}{\textbf{Weighted messages centrality, $\sigma^{v_{\omega w}}$}} \\
        \midrule
        1  & Chamartín -- Begoña                 & 616.31 & & 1  & Príncipe Pío -- Lago                & 3.545e+16 \\
        2  & Pacífico -- Puente de Vallecas      & 605.21 & & 2  & Casa de Campo -- Colonia Jardín     & 3.461e+16 \\
        3  & Pueblo Nuevo -- Ascao               & 604.99 & & 3  & Lago -- Batán                       & 3.307e+16 \\
        4  & Casa de Campo -- Colonia Jardín     & 564.95 & & 4  & Pacífico -- Puente de Vallecas      & 3.276e+16 \\
        5  & Almendrales -- Legazpi              & 540.83 & & 5  & Casa de Campo -- Batán              & 3.096e+16 \\
        6  & García Noblejas -- Ascao            & 532.22 & & 6  & Lavapiés -- Sol                     & 3.081e+16 \\
        7  & Aviación Española -- Colonia Jardín & 531.66 & & 7  & Moncloa -- Argüelles                & 2.976e+16 \\
        8  & Príncipe Pío -- Lago                & 529.58 & & 8  & Gregorio Marañón -- Alonso Martínez & 2.974e+16 \\
        9  & Fuencarral -- Begoña                & 528.84 & & 9  & Chamartín -- Plaza de Castilla      & 2.918e+16 \\
        10 & Nueva Numancia -- Puente de Vallecas & 519.18 & & 10 & Almendrales -- Legazpi              & 2.776e+16 \\
        \midrule
        
        \multicolumn{3}{c}{\textbf{Messages connection centrality, $\sigma^{v_m-CONN}$}} & & \multicolumn{3}{c}{\textbf{Weighted messages connection centrality, $\sigma^{v_{\omega w}-CONN}$}} \\
        \midrule
        1  & La Elipa -- Ventas                  & 110.45 & & 1  & Moncloa -- Argüelles                & 1.063e+16 \\
        2  & Estrella -- Sáinz de Baranda        & 105.01 & & 2  & Moncloa -- Ciudad Universitaria     & 0.524e+16 \\
        3  & Ventilla -- Plaza de Castilla       & 102.71 & & 3  & Puerta de Arganda -- San Cipriano   & 0.430e+16 \\
        4  & Guzmán el Bueno -- Francos Rodríguez & 100.26 & & 4  & Lavapiés -- Embajadores             & 0.301e+16 \\
        5  & Pacífico -- Puente de Vallecas      & 94.32  & & 5  & Sol -- Tirso de Molina              & 0.285e+16 \\
        6  & La Elipa -- La Almudena             & 91.57  & & 6  & Lavapiés -- Sol                     & 0.264e+16 \\
        7  & Francos Rodríguez -- Valdezarza     & 90.75  & & 7  & Callao -- Plaza de España           & 0.253e+16 \\
        8  & Pueblo Nuevo -- Ciudad Lineal       & 89.51  & & 8  & Gran Vía -- Sol                     & 0.253e+16 \\
        9  & Feria de Madrid -- Mar de Cristal   & 88.69  & & 9  & Aeropuerto T-4 -- Barajas           & 0.252e+16 \\
        10 & Vinateros -- Estrella               & 86.97  & & 10 & Callao -- Sol                       & 0.248e+16 \\
        \midrule
        
        \multicolumn{3}{c}{\textbf{Messages intermediation centrality, $\sigma^{v_m-INTER}$}} & & \multicolumn{3}{c}{\textbf{Weighted messages intermediation centrality, $\sigma^{v_{\omega w}-INTER}$}} \\
        \midrule
        1  & Chamartín -- Begoña                 & 533.49 & & 1  & Príncipe Pío -- Lago                & 3.464e+16 \\
        2  & Pueblo Nuevo -- Ascao               & 521.29 & & 2  & Casa de Campo -- Colonia Jardín     & 3.304e+16 \\
        3  & Casa de Campo -- Colonia Jardín     & 515.22 & & 3  & Lago -- Batán                       & 3.223e+16 \\
        4  & Pacífico -- Puente de Vallecas      & 510.89 & & 4  & Pacífico -- Puente de Vallecas      & 3.138e+16 \\
        5  & Príncipe Pío -- Lago                & 475.22 & & 5  & Casa de Campo -- Batán              & 3.026e+16 \\
        6  & Almendrales -- Legazpi              & 472.88 & & 6  & Lavapiés -- Sol                     & 2.817e+16 \\
        7  & Aviación Española -- Colonia Jardín & 469.34 & & 7  & Chamartín -- Plaza de Castilla      & 2.801e+16 \\
        8  & García Noblejas -- Ascao            & 463.63 & & 8  & Gregorio Marañón -- Alonso Martínez & 2.798e+16 \\
        9  & Fuencarral -- Begoña                & 455.76 & & 9  & Conde de Casal -- Sáinz de Baranda  & 2.692e+16 \\
        10 & Nueva Numancia -- Puente de Vallecas & 445.08 & & 10 & Almendrales -- Legazpi              & 2.687e+16 \\
\bottomrule
\end{tabular}%
}
\caption{Top 10 edges comparison between unweighted and node-weighted messages centrality.}\label{tab: Metro top10_messages}%
\end{table}

\section{Some conclusions}\label{sec13}

In this work, we have introduced the $v$-Shapley edge centrality, a novel functionality-driven framework based on cooperative game theory, specifically the link game \citep{borm1992position}, that evaluates edges by both their topological position and their capacity to enhance cooperation between nodes to achieve the network’s common goal.

We analysed the measure theoretically, decomposing the metric and isolating an edge's connection capacity from its intermediation role using the approach outlined in \cite{dietzenbacher2017decomposition}. We then derived closed-form expressions for attachment (cost-sharing) and message (information transmission) edge centralities in trees to provide a further insight into the behaviour of these measures. Furthermore, we extended both measures to incorporate a priori node importance to provide node-weighted variants.

Finally, we validated our framework on the 9/11 covert network and the Madrid Metro network using the attachment and message games, respectively. These applications
show how incorporating network functionality and node heterogeneity can
substantially change edge rankings and reveal different dimensions of link
importance.

While computing $v$-Shapley edge centralities in large-scale networks can be approximated via existing polynomial methods \citep{castro2009polynomial, algaba2024connection}, developing specialized algorithms, particularly for structural decomposition, remains an important computational challenge. Future research should also explore the theoretical properties of the proposed metrics.

\section*{Data Availability Statement}
The data supporting the findings of this study are available in public repositories and upon request. The adjacency list for the Madrid Metro network is available in GitHub (\url{https://github.com/jvicentem/madrid_metro_adjacency_list/tree/master}). Passenger flux data for Madrid Metro stations are available in the Metro de Madrid Transparency Portal (\url{https://www.metromadrid.es/es/transparencia/proyectos-y-datos#panel1}). Network data for the 9/11 covert network are available from the corresponding author upon reasonable request.
No other data were generated or analysed during this study.

Passenger usage data for Madrid Metro stations were obtained from the dataset Utilizaciones por estaciones, published by Metro de Madrid S.A. and available through its official Transparency Portal (https://www.metromadrid.es/es/transparencia/proyectos-y-datos). The dataset contains historical station-level data from 2018 onwards. The 2025 observations were used to construct the node weights in our analysis.

\section*{CRediT autorship contribution statement}

\textbf{Laia Adell:} Conceptualization, Methodology, Formal analysis, Original draft preparation, Writing. \textbf{Elisenda Molina:} Conceptualization, Methodology, Supervision, Validation. \textbf{Juan Tejada:} Conceptualization, Methodology, Supervision, Validation.

\section*{Funding statement}

This research has been
supported by I+D+i research project PR27/25-32473 from Universidad Complutense de Madrid.

\bibliographystyle{elsarticle-harv} 
\bibliography{References}

\end{document}